# Optical Signatures of Charge-Density-Wave Depinning and Sliding in Quasi-One-Dimensional Nanowires

Zahra Ebrahim Nataj[1,2], Maedeh Taheri[1,2], Subhajit Ghosh[1,2], Nicholas Sesing[3], Tina T. Salguero[3], Roger K. Lake[4], and Alexander A. Balandin [1,2,5*]

[1]Department of Materials Science and Engineering, University of California, Los Angeles, California 90095 USA

[2]California NanoSystems Institute, University of California, Los Angeles, California 90095 USA

[3]Department of Chemistry, University of Georgia, Athens, GA 30602 USA

[4]Department of Electrical and Computer Engineering, University of California, Riverside, California, 92521 USA

[5]Center for Quantum Science and Engineering, University of California, Los Angeles, California, 90095 USA

[*] Corresponding author: balandin@seas.ucla.edu (A.A.B.)

# Abstract

Charge-density-wave materials exhibit complex nonequilibrium dynamics under applied electric fields, and their lattice-level response at the depinning transition remains incompletely understood. We combine electrical transport measurements with *in situ* Raman spectroscopy to investigate the bias-dependent phonon response of quasi-one-dimensional van der Waals nanowires of three representative materials: *o*-$TaS_3$, $(TaSe_4)_2I$, and $NbSe_3$. All three exhibit similar non-linear current-voltage characteristics, but their Raman responses are markedly different. In *o*-$TaS_3$ nanowires, the optical phonons reveal a non-monotonic evolution, characterized by pronounced hardening above the depinning threshold followed by softening in the sliding electron-phonon condensate state. In contrast, $NbSe_3$ and $(TaSe_4)_2I$ exhibit negligible changes in phonon frequency but pronounced bias-dependent Raman intensity modulation. The intensity response reflects a combination of bias-dependent optical coupling and material-specific changes in the Raman response associated with the electric-field-driven charge-density-wave state. The contrasting behavior across the three systems highlights the interplay of lattice dynamics, electronic screening, and Raman susceptibility in electron-phonon condensate dynamics near the depinning threshold.

# I. INTRODUCTION

Low-dimensional charge-density-wave (CDW) materials provide a model platform for studying collective electronic states and their coupling to lattice degrees of freedom. In certain quasi-one-dimensional (quasi-1D) van der Waals conductors, strong electron–phonon interactions lead to a periodic modulation of the electronic density, accompanied by a lattice distortion, which opens an energy gap at the Fermi surface[1,2]. The resulting CDW state exhibits rich nonequilibrium phenomena under applied electric fields, including pinning of the CDW by impurities and depinning above a threshold electric field, where collective sliding sets in[1]. The CDW modulation is written as $\rho(x,t) = \rho_0 + \rho_1 \cos[Qx + \phi(x,t)]$, where $\rho_0$ is the unperturbed electron density, $\rho_1$ is the amplitude of the CDW, $Q$ is the CDW wave vector, and $\phi$ is its phase. Impurities pin the phase below the threshold field, such that its time-averaged velocity vanishes. Above the threshold, the phase acquires a finite average velocity and produces collective CDW transport, with current density $j_{\mathrm{CDW}} \propto \langle \partial\phi/\partial t \rangle$. The nonlinear current above the quasiparticle background therefore provides an experimental measure of the collective sliding response[1,3]. Recent years have witnessed a renewed interest in CDW phenomena driven by the emergence of previously unexplored quasi-1D and quasi-two-dimensional (quasi-2D) van der Waals materials with strongly correlated electron-phonon condensate phases[4–6]. Modern nanofabrication and characterization techniques allow one to address CDW phenomena with more advanced tool sets. The rebirth of the CDW field can also be viewed in the general context of 2D and 1D van der Waals materials research, which has a broad base in physics and engineering communities[7–9].

Among quasi-1D CDW compounds, *o*-$TaS_3$, $(TaSe_4)_2I$, and $NbSe_3$ have been studied extensively due to their well-defined CDW transitions and strong nonlinear transport responses. The first material, *o*-$TaS_3$, undergoes a single Peierls transition at $T_{\mathrm{p}} \approx 220$ K, leading to a fully gapped insulating ground state at low temperature[1,10]. This polymorph, despite being within the monoclinic C2/*m* space group, will continue to be referenced to as *o*-$TaS_3$ to be consistent with ongoing literature[11]. The second material, $(TaSe_4)_2I$, forms an incommensurate CDW phase at $T_{\mathrm{p}} \approx 260$ K, undergoing a Peierls-like transition, which is accompanied by the opening of a gap of approximately 260 meV[12–15]. In contrast, $NbSe_3$ undergoes two CDW transitions at $T_{P1} \approx 145$ K and $T_{P2} \approx 59$ K, corresponding to the formation of CDW gaps on distinct sections of the Fermi surface. Because parts of the Fermi surface remain ungapped, $NbSe_3$ remains partially metallic even deep in the CDW phase, allowing normal carrier transport to coexist with collective conduction arising from CDW sliding[1,16,17]. These differences make the three materials an ideal set for comparative investigation of how CDW order, electronic screening, and lattice dynamics evolve under external driving.

Electrical transport measurements on these compounds have firmly established nonlinear current–voltage (I-V) characteristics associated with CDW pinning and depinning. Below the threshold voltage, the CDW remains pinned, and thermally excited quasiparticles dominate transport, while above the threshold, the collective CDW contribution leads to a sharp increase in conductivity. Extensive work has characterized threshold fields, noise spectra, mode locking, and sliding dynamics in these systems[1,2,20–22,10,12,14–19]. However, electrical measurements alone provide limited insight into how the lattice and electronic polarizability respond locally and dynamically at the depinning transition. Understanding the energy dissipation mechanisms of CDWs requires a closer look at what happens with lattice vibrations, *i.e*., phonons, at the depinning threshold and right after the establishment of the CDW sliding regime.

Raman spectroscopy is a powerful, symmetry-selective probe of lattice vibrations and their coupling to electronic order. Temperature-dependent Raman studies have been widely used to reveal changes and anomalies at CDW transition temperatures to understand the electron–phonon coupling and lattice symmetry [23–27]. However, little attention has been paid to Raman spectroscopy under applied electric bias, particularly in the regime where the CDW depins and enters a nonequilibrium sliding state. Early work on *o*-$TaS_3$ reported an electric-field–induced shift of a Raman-active phonon at 120 K, where phonon softening was observed once the applied field exceeded the threshold for non-Ohmic conduction[28]. In a separate study on $(TaSe_4)_2I$, *in situ* Raman measurements performed at 120 K under applied voltages up to 8 V revealed a pronounced suppression of Raman peak intensity with increasing bias, which was interpreted as a signature of a transition toward a non-CDW state[29]. Beyond these examples, no systematic bias-dependent Raman investigations of CDW materials were reported. Such measurements offer a direct optical probe of electric-field-induced modifications to phonon self-energies, electronic screening, polarizability, and overall optical response, thereby providing information that is complementary to conventional transport studies of CDW depinning and sliding.

## II. EXPERIMENTAL RESULTS

In this work, we combine electrical transport and *in situ* Raman spectroscopy to investigate the bias-dependent vibrational response of *o*-$TaS_3$, $(TaSe_4)_2I$, and $NbSe_3$ nanowire devices across the CDW depinning transition. By systematically comparing phonon frequency shifts and intensity modulations under applied bias, we identify distinct material-dependent responses that reflect differences in CDW gap structure, electronic screening, and coupling between lattice and collective electronic modes. We find that *o*-$TaS_3$ exhibits a bias-induced phonon frequency anomaly, whereas $(TaSe_4)_2I$ and $NbSe_3$ primarily exhibit Raman intensity modulations. We attribute these contrasting responses to differences in CDW gap structure, residual metallic carriers, and electronic screening. Our results demonstrate that bias-dependent Raman spectroscopy provides a sensitive optical probe of CDW depinning and highlights important differences between different CDW systems. They also shed light on CDW interaction with the lattice, which may hold the key to understanding the CDW energy dissipation.

Figure 1 (a-c) presents the crystal structures of quasi-1D CDW materials *o*-$TaS_3$, $(TaSe_4)_2I$, and $NbSe_3$ along their chain directions. For our synthesized samples, structures were confirmed by powder X-ray diffraction (PXRD) (Figures S1 and S3), and compositions were confirmed by energy-dispersive spectroscopy (EDS) (Figures S2 and S4). Figure 1 (d-f) shows the Raman spectra of *o*-$TaS_3$, $(TaSe_4)_2I$, and $NbSe_3$ at room temperature (RT), respectively. Details of the Raman spectroscopy measurements and experimental configuration are provided in the Methods section. The well-identifiable Raman-active modes are observed, confirming the crystallinity and structural quality of the samples. Lorentzian fitting was applied to the Raman peaks, with the fitted components indicated as shaded areas.

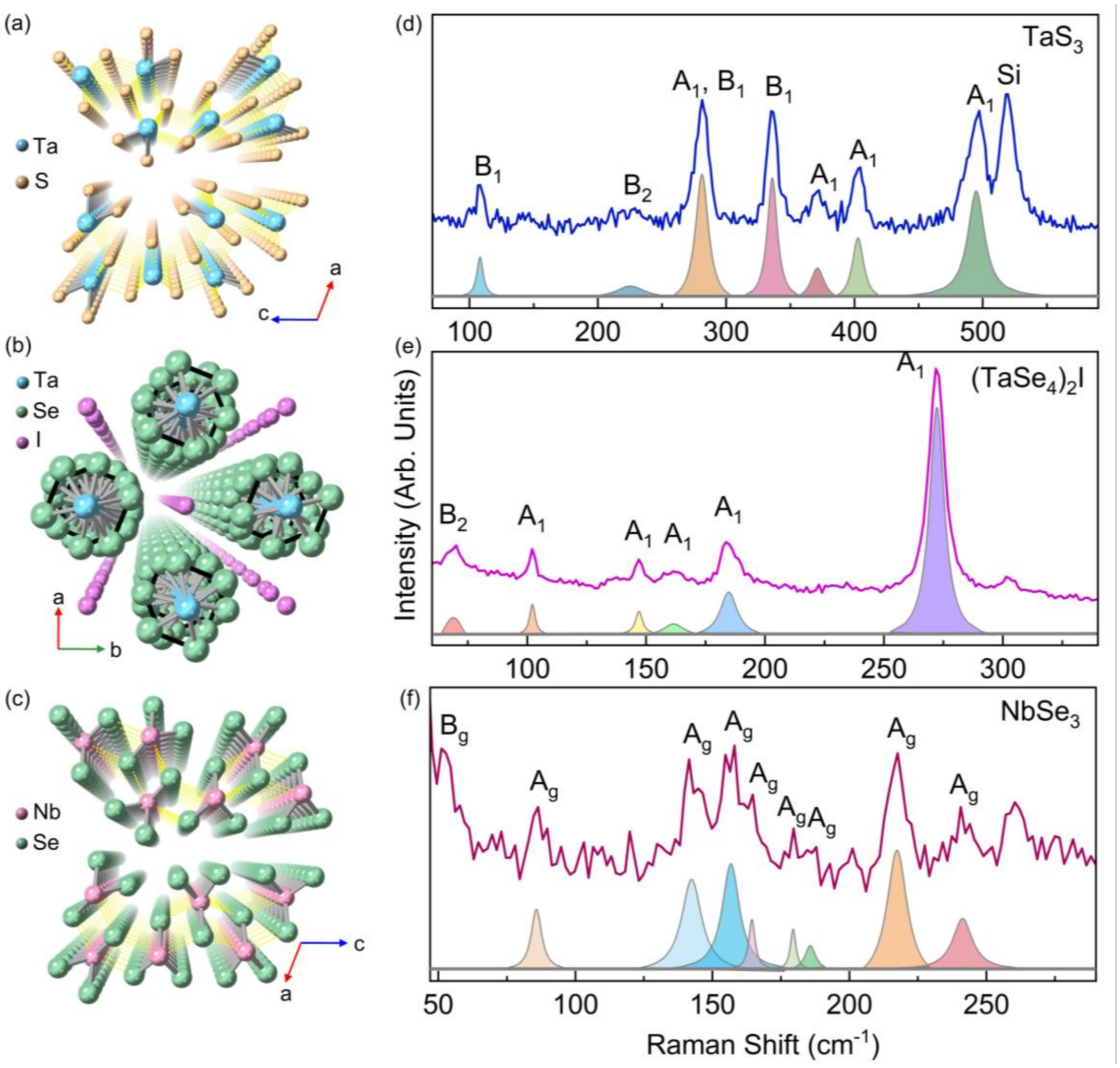

**Figure 1:** (a-c) Crystal structures of quasi-1D CDW materials *o*-$TaS_3$, $(TaSe_4)_2I$, and $NbSe_3$, respectively. (d-f) Room-temperature Raman spectra of *o*-$TaS_3$, $(TaSe_4)_2I$, and $NbSe_3$, with the corresponding vibrational mode symmetries indicated. Experimental spectra were fitted with Lorentzian functions, and the components are shown as shaded areas.

Figure 2 (a) illustrates the device geometry and the measurement setup used in the *in situ* Raman study. Figures 2 (b) and (c) show scanning electron microscopy (SEM) images of representative $(TaSe_4)_2I$ and $NbSe_3$ devices, respectively. The device structure displays nanowires contacted by lithographically defined electrodes with well-controlled channel lengths. In both devices, the middle channels, with lengths of ~ 7 µm and 10 µm for $(TaSe_4)_2I$ and $NbSe_3$, respectively, were used for the measurements. The cross-sectional dimensions of the devices were on the order of (50 nm -100 nm) × (300 nm -700 nm). In Figures 2 (b) and (c), pseudo-coloring was applied to enhance the contrast between the nanowires, contacts, and substrate for clarity. The device geometries allow reliable determination of I-V characteristics and facilitate spatially resolved Raman measurements under applied electric bias. For the $o$-$TaS_3$ device (see Figure S5), the nanowire with a longer length was directly connected to the silver paste contacts. The exfoliated wire length allowed for this simplified contact geometry, and the silver paste provided good electrical contact to the nanowire. All measurements were performed at temperatures below the CDW transition temperature $T_P$. Additional details of device fabrication and experimental procedures are provided in the Methods section.

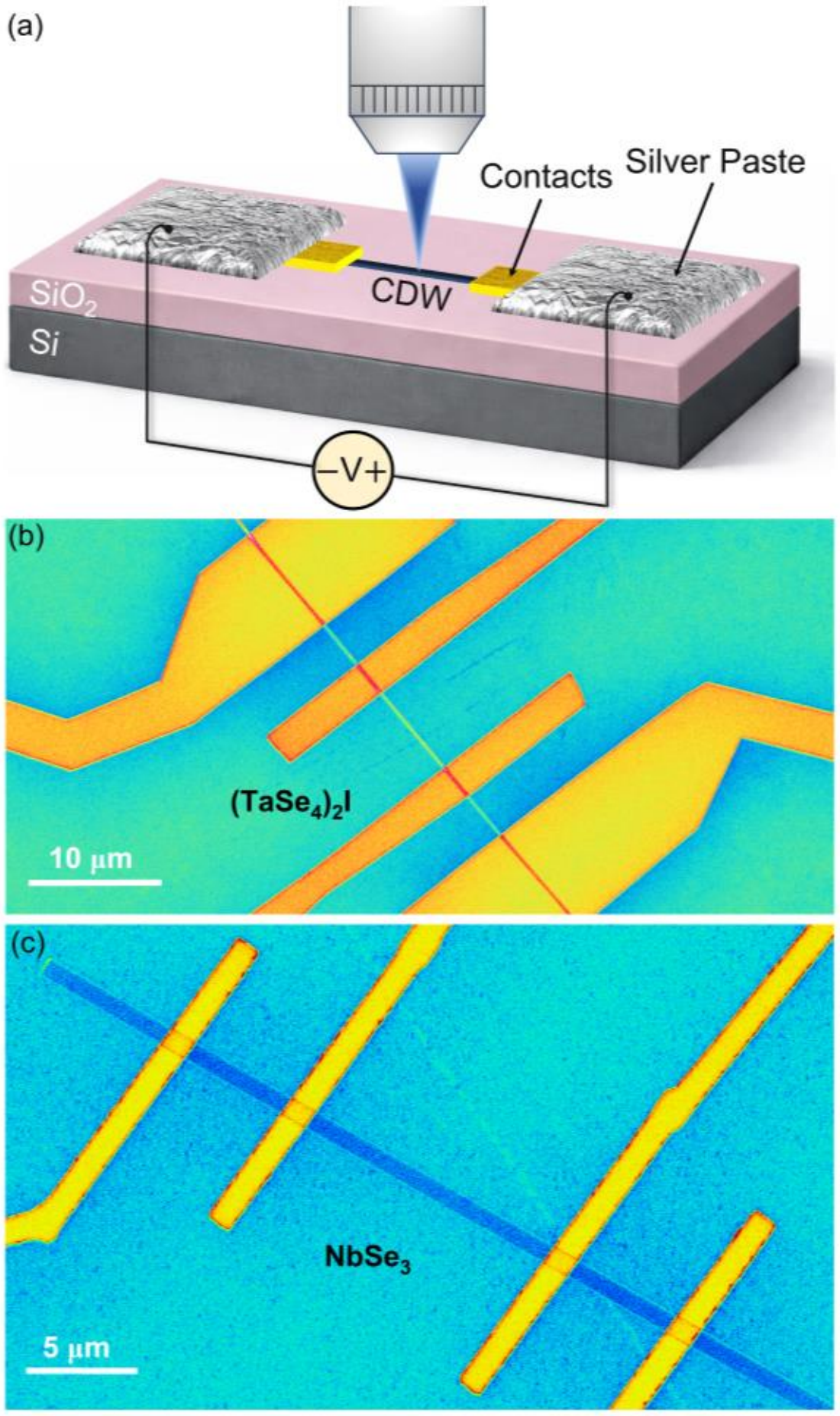

**Figure 2:** (a) Schematic illustration of the device geometry used for simultaneous electrical transport and *in situ* Raman measurements, showing the nanowire contacted by electrodes connected to large-area silver paste pads. (b-c) Scanning electron microscopy (SEM) images of representative $(TaSe_4)_2I$ and $NbSe_3$ devices, respectively. Pseudocolors are used for clarity.

Figure 3 shows the I-V characteristics of two representative *o*-$TaS_3$ devices measured at 100 K over a range of applied voltages. First, the I-V characteristics were evaluated to determine the onset of the CDW depinning. As seen in Figures 3 (a) and (c), both devices exhibit nonlinear transport with well-defined threshold voltages $V_{\text{th}}$ of approximately 100 mV and 65 mV for device 1 and device 2, respectively, marking the start of CDW contribution to the current. Importantly, the I–V characteristics were also measured with the excitation laser on, under the same illumination conditions used for the bias-dependent Raman measurements. Thus, the depinning threshold voltages were determined directly under the experimental conditions employed for the Raman analysis, allowing a consistent comparison between the electrical transport and phonon responses near the onset of CDW sliding. The bias dependence of the Raman peak position at ~290 $cm^{-1}$ is plotted in Figure 3 (b) and (d) for device 1 and device 2. Near the depinning threshold, this mode exhibits noticeable hardening, ~ 1 $cm^{-1}$, followed by softening at higher applied bias. The 290 $cm^{-1}$ mode has been reported to be particularly sensitive to CDW formation and exhibits pronounced anomalies in temperature-dependent Raman measurements[23,24]. This mode has been assigned to the $A_1$ and $B_1$ symmetries and involves atomic motions dominated by Ta displacements[24]. Because the CDW in *o*-$TaS_3$ originates primarily from the Ta $d$-electron bands, the strong temperature dependence of this Raman mode is naturally linked to the participation of Ta atoms in the CDW-related lattice distortion[24]. Other Raman modes do not show systematic bias dependence within the experimental resolution. The Raman modes at 339 $cm^{-1}$ and 406 $cm^{-1}$ for this material are shown in Figure S6 (a). While the phonon softening observed at high applied bias is consistent with previously reported results[28], the phonon hardening detected just above the CDW depinning threshold has not been reported before. This distinct behavior indicates a strong coupling between lattice vibrations and the electrically driven CDW state post depinning. It is consistent with the near-threshold plastic-flow regime discussed below. The Raman peak intensities and full width at half maximum (FWHM) were also extracted from the fitting procedure and are plotted as a function of applied bias in Figures S6 (b–d) and S7, respectively. In contrast to the frequency response, the peak intensities and FWHM values do not exhibit a systematic dependence on bias and instead show scattered variations without a clear trend.

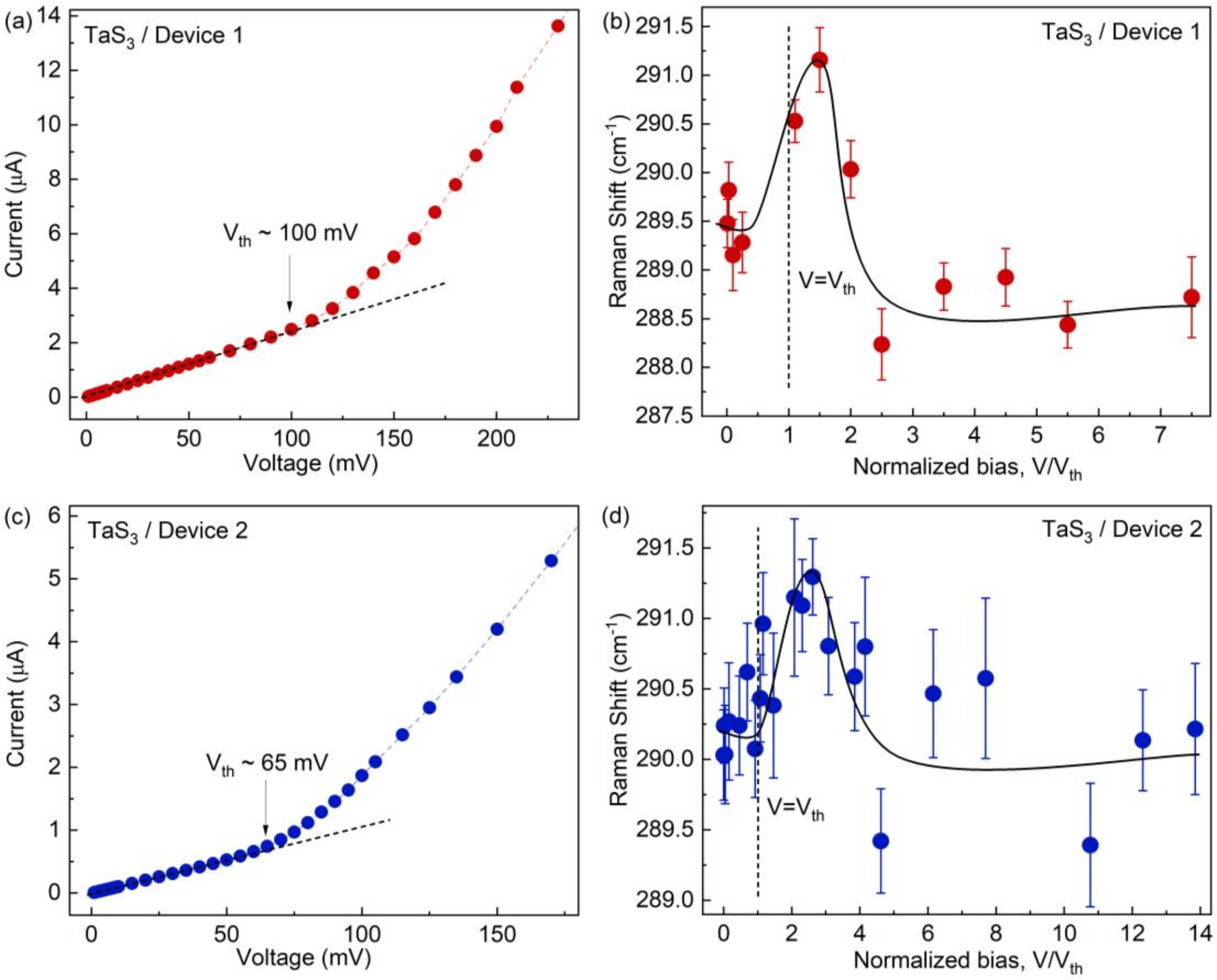

**Figure 3:** Current−voltage characteristics of the $o$-$TaS_3$ devices measured at 100 K for (a) device 1 and (c) device 2. $V_{\mathrm{th}}$ indicates the threshold voltage where the depinning starts. The spectral position of the 290 $cm^{-1}$ peak in Raman spectra as a function of normalized bias, $V/V_{\mathrm{th}}$, for (b) device 1 and (d) device 2. The vertical dashed line indicates the CDW depinning threshold, $V = V_{\mathrm{th}}$. The error bars show the experimental uncertainty. The solid lines are for visual guidance.

To rule out Joule self-heating, we estimated the temperature rise using a heat conduction model based on Fourier’s law. The dissipated power was calculated as $P = IV$, using the voltage and corresponding current at the bias where the phonon softening was observed. The estimated temperature rise evaluates whether Joule heating could account for the observed softening at this bias. Heat flow was assumed to occur predominantly through the $SiO_2$ layer into the underlying Si substrate, which acts as an efficient thermal sink. The temperature increase was calculated as $\Delta T = PR_T$, where the total thermal resistance is given by $R_T = R_{\mathrm{ox}} + R_{\mathrm{int}}$. Here, $R_{\mathrm{ox}} = T_{\mathrm{ox}}/(k_{\mathrm{ox}}LW)$ represents the thermal resistance of the oxide layer, and $R_{\mathrm{int}} = 1/(GLW)$ accounts for the thermal boundary resistance at the nanowire–substrate interface. In these expressions, $T_{\mathrm{ox}}$ and $k_{\mathrm{ox}}$ are the thickness and thermal conductivity of the oxide, $L$ and $W$ are the device dimensions, and $G$ is the thermal boundary conductance. Using representative parameters $I = 95\ \mu\mathrm{A}$, $V = 0.75\ \mathrm{V}$, $T_{\mathrm{ox}} = 300\ \mathrm{nm}$, $k_{\mathrm{ox}} = 1\ \mathrm{W\,m^{-1}K^{-1}}$, $L = 150\ \mu\mathrm{m}$, and $W = 1.5\ \mu\mathrm{m}$, and assuming a conservative value of $G = 15\ \mathrm{MW\,m^{-2}K^{-1}}$,[30,31] we estimate a temperature rise $\Delta T$ below 1 K. This small increase indicates that Joule heating is negligible and cannot account for the observed phonon softening response. The contribution of laser heating was independently evaluated using Raman thermometry. Temperature-dependent Raman measurements were combined with laser-power-dependent measurements at a stage temperature of 100 K to estimate the local temperature rise under optical excitation. The analysis indicated a laser-induced temperature increase of approximately 6 K under the experimental illumination conditions (Figure S8). Since the incident laser power was maintained constant throughout the bias-dependent measurements, its contribution represents a baseline temperature offset rather than a bias-dependent heating effect. The I–V characteristics were also monitored under the same illumination conditions, ensuring consistency between the determination of the depinning threshold and the Raman response.

Figure 4 displays the current transport data and Raman response of a $(TaSe_4)_2I$ device measured at 180 K. The I–V characteristic in Figure 4 (a) exhibits a pronounced depinning threshold at $V_{\mathrm{th}} \approx 320\ \mathrm{mV}$. The spectra shown in Figure 4 (b) represent the Lorentzian fitting of the measured Raman data. The peak intensity at 191 $cm^{-1}$ is scaled by a factor of nine for display purposes only. Unlike in *o*-$TaS_3$, the Raman peaks of the $(TaSe_4)_2I$ nanowire device did not show a clear difference between the pinning and depinning regions. The observed changes remained within fitting and instrumental uncertainty (see Figure S9 (a)). In contrast, the Raman intensities show pronounced bias dependence. The absolute intensities of the 191 $cm^{-1}$ and 273 $cm^{-1}$ modes decrease near $V_{\mathrm{th}}$, accompanied by a concurrent reduction of the Raman intensity from the underlying Si substrate (Figure S9 (b-d)). This variation is attributed to the changed reflectivity and/or absorption of the CDW material on top of the Si substrate, which modulates the interaction volume for Raman scattering in Si. We normalized the intensity of each $(TaSe_4)_2I$ Raman mode to the simultaneously measured Si peak Raman intensity. The normalized intensities, $I_{191}/I_{\mathrm{Si}}$ and $I_{273}/I_{\mathrm{Si}}$, retain a pronounced minimum near the depinning threshold followed by partial recovery above $V_{\mathrm{th}}$ [Fig. 4(c, d)]. The persistence of the anomaly after Si normalization indicates that the intensity response might not be solely due to a change in the dielectric properties of the CDW material and may include an additional material-dependent contribution to the measured Raman response at depinning.

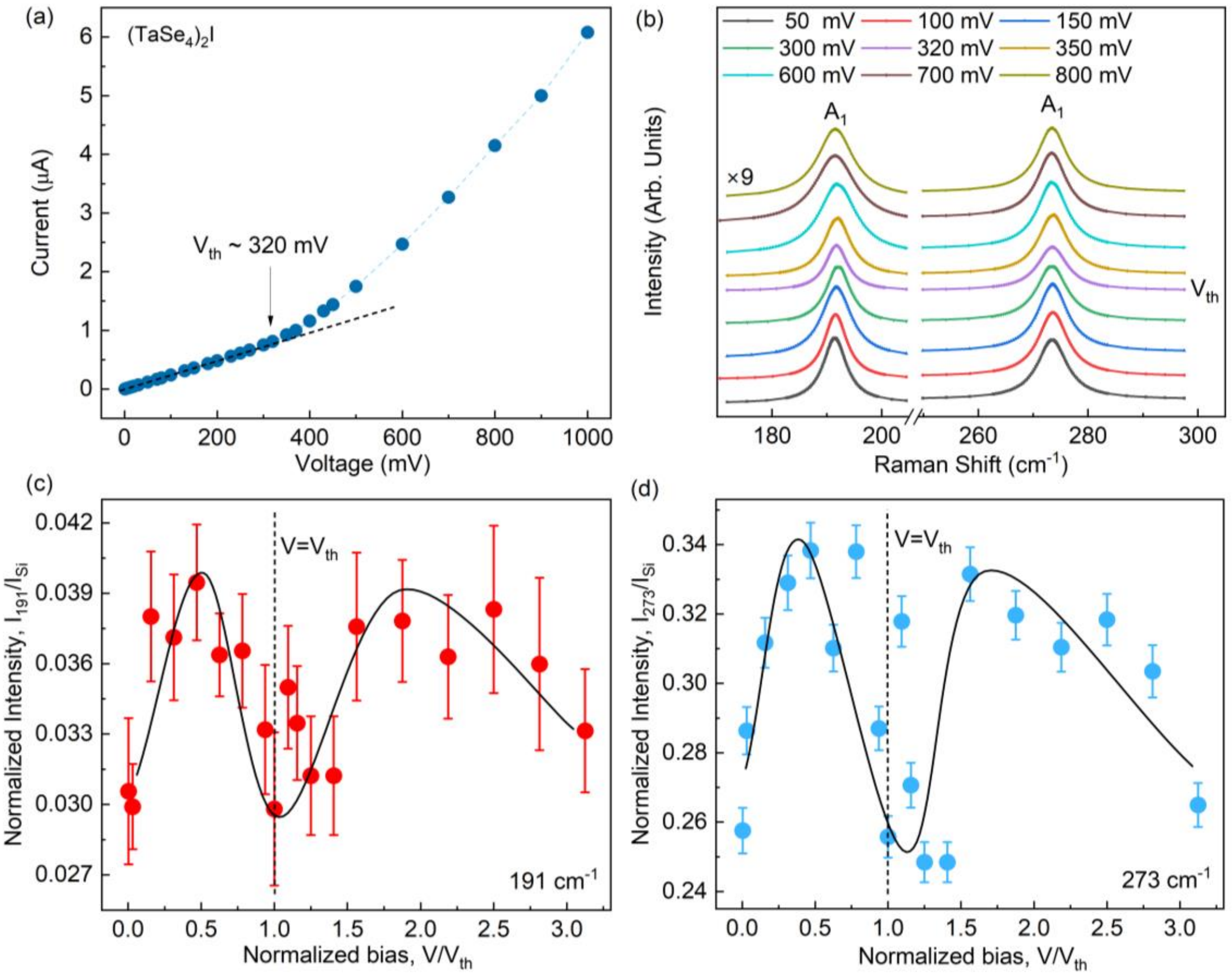

**Figure 4:** (a) Current−voltage characteristics of the $(TaSe_4)_2I$ device measured at 180 K with a threshold voltage of $V_{th}$ ~ 320 mV. (b) Selected Raman spectra of the $(TaSe_4)_2I$ nanowire device measured at different bias voltages at T = 180 K. The intensity of 191 $cm^{-1}$ Raman peak was multiplied by a factor of 9 (×9) for clarity. The curves show Lorentzian fits to the experimental spectra. The normalized intensities of peaks in Raman spectra with respect to silicon peak intensity as a function of normalized bias, $V/V_{th}$, for (c) 191 $cm^{-1}$ and (d) 273 $cm^{-1}$. The vertical dashed line indicates the CDW depinning threshold, $V = V_{th}$. The error bars show the experimental uncertainty. The solid lines are for visual guidance.

In Figure 5, we present the measurements for an $NbSe_3$ nanowire device at 100 K. The I–V characteristic in Figure 5 (a) reveals CDW depinning at a voltage of $V_{th} \approx 40$ mV. Figure 5 (b) displays selected Raman spectra reconstructed from Lorentzian fits to the experimental data. A similar analysis was performed for $NbSe_3$. The absolute Raman intensities of the 144 $cm^{-1}$ and 218 $cm^{-1}$ modes decrease on approaching the depinning region, together with a reduction in the Si substrate intensity (Figure S10 (b-d)), again indicating a substantial modulation of the optical properties of the CDW material on top of the Si substrate. However, normalization to the Si response reveals a distinct residual material-dependent response. Both $I_{144}/I_{Si}$ and $I_{218}/I_{Si}$ reach a minimum below or near $V_{th}$ and increase strongly after depinning, with the enhancement being particularly pronounced for the 218 $cm^{-1}$ mode (see Fig. 5(c, d)). Thus, while bias-dependent optical effects contribute to the changes in the absolute Raman intensity, they do not fully account for the observed response. The residual mode-dependent variation suggests an additional change in the Raman scattering response associated with the electrically driven CDW state. The frequency dependence on applied biases is shown in Figure S10 (a). Similar to $(TaSe_4)_2I$, Raman shifts change slightly and therefore do not constitute a clear and systematic trend. Likewise, no systematic bias dependence of the Raman linewidth is observed for the measured $(TaSe_4)_2I$ and $NbSe_3$ Raman modes (Figures S11 and S12, respectively).

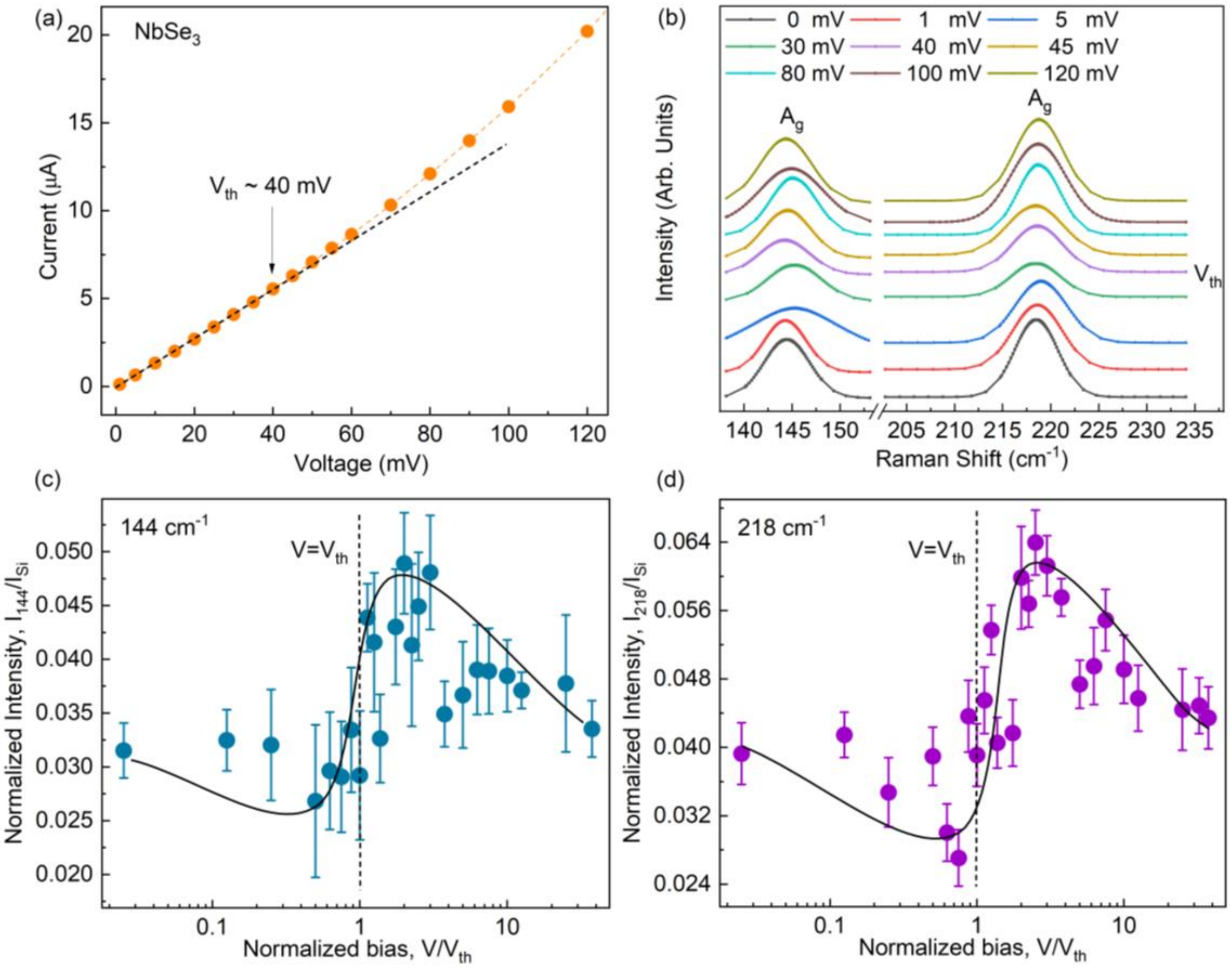

**Figure 5:** (a) Current−voltage characteristics of the $NbSe_3$ device measured at 100 K with a threshold voltage of $V_{\mathrm{th}}$ ~ 40 mV. (b) Selected Raman spectra of the $NbSe_3$ nanowire device measured at different bias voltages at T = 100 K. The curves show Lorentzian fits to the experimental spectra. The normalized intensities of peaks in Raman spectra with respect to the silicon peak intensity as a function of normalized bias, $V/V_{\mathrm{th}}$, for (c) 144 $cm^{-1}$ and (d) 218 $cm^{-1}$. The vertical dashed line indicates the CDW depinning threshold, $V = V_{\mathrm{th}}$. The error bars show the experimental uncertainty. The solid lines are for visual guidance.

## III. DISCUSSION

A bias-dependent Raman frequency shift requires that the applied electric field and the onset of CDW depinning measurably renormalize the optical phonon self-energy being probed – via changes in electron–phonon coupling, screening, and field-induced strain[32–34]. Independent elastic measurements provide evidence that CDW depinning perturbs the coupled CDW – lattice system. In *o*-$TaS_3$, the Young’s modulus decreases above threshold while the internal friction increases strongly, indicating substantial changes in the low-frequency mechanical response upon depinning[35–38]. These elastic measurements probe a different frequency and length scale from the optical phonons measured here and therefore cannot be directly translated into a Raman-frequency shift. Nevertheless, they provide complementary evidence that the lattice environment is modified when the CDW depins. Raman-active phonon frequencies are determined by microscopic interatomic restoring forces and phonon self-energies. Consequently, the observed Raman anomaly may reflect a corresponding microscopic modification of the local lattice and electron–phonon interactions associated with the driven CDW state.

To illustrate how changes in the CDW configuration may influence the Raman-active phonon frequencies, we consider a Landau-type phenomenological expansion in terms of the CDW amplitude and spatial phase gradients. Writing the CDW order parameter as $\psi = \Delta e^{i\varphi}$, where $\Delta$ and $\varphi$ represent the CDW amplitude and phase, respectively, the leading symmetry-allowed couplings of a zone center optical phonon to the CDW give

$$\omega^2 = \omega_0^2 + g\langle|\psi|^2\rangle + h\langle(\partial_x \phi)^2\rangle + k\langle\partial_x \phi\rangle \qquad (1)$$

where $\omega_0$ is the reference phonon frequency, $g$, $h$, and $k$ are phenomenological coupling coefficients, and the brackets denote spatial and temporal averages over the Raman-probed region. The first term describes the coupling of the phonon to the CDW amplitude, which is associated with the temperature-dependent frequency shifts previously reported in *o*-$TaS_3$ [23,24]. The second term represents the coupling to the CDW phase distortions, including fluctuations of the phase gradient and the square of the mean strain. The third term is the coupling to the mean CDW strain, which corresponds to a local shift in the CDW wave vector and can become particularly important near electrical contacts[39–42]. The “narrow band noise” frequency associated with CDW sliding lies in the frequency range of 100 kHz to 1 GHz[43–45]. In our previous study of electrical gating of *o*-$TaS_3$ CDW nanowires, we obtained CDW fundamental frequencies of 50 MHz to 800 MHz[46], depending on the current level and the channel dimensions; the CDW current is related to the frequency as $J_{CDW} = n_{CDW} e \lambda f_0$, where $J_{CDW}$ is CDW current density, $n_{CDW}$ is the condensate carrier density, $e$ is an electron charge, $\lambda$ is CDW wavelength and $f_0$ is fundamental frequency. In comparison, the phonon frequency is $\sim 290\ \mathrm{cm}^{-1} = 8.7$ THz, so that the phonon oscillates at least $8.7 \times 10^3$ times during one period of the collective CDW motion. Thus, the phonon adiabatically follows the local distortion due to CDW sliding, and the bias dependence enters only through the configuration of the driven condensate.

The non-monotonic frequency evolution of the ~290 $cm^{-1}$ mode of *o*-$TaS_3$, characterized by hardening near the depinning threshold followed by softening at higher bias, can be understood in terms of the competing contributions in the phonon-frequency equation. Near threshold, the transition toward collective sliding can involve plastic flow, local phase slips, and enhanced spatial phase distortions[47,48]. Electronic noise measurements have also revealed increased low-frequency fluctuations near the depinning threshold, consistent with intermittent CDW dynamics and phase-slip processes[20]. Such processes can increase $\langle(\partial_x \phi)^2\rangle$, thereby enhancing the effective phonon restoring force when the coupling coefficient $h$ is positive. At higher applied bias, the establishment of more sustained CDW sliding can promote dynamical ordering of the moving condensate, reducing phase distortions and the density of phase-slip defects[48–50]. The resulting decrease in the phase-distortion contribution can account for the peak in the frequency shift near threshold and the subsequent phonon softening. Near the contacts, the phase slips that convert CDW current into normal current are preceded by a CDW strain that grows with the CDW current [39,42,51,52]. This region contributes to all three terms in Eq. (1). The amplitude $|\psi|$ is suppressed in the phase-slip cores, the mean strain enters linearly through the coupling $k$, and both the mean strain and the slip cores increase $\langle(\partial_x \phi)^2\rangle$. Because these contact-related contributions grow monotonically with the CDW current, they set the frequency at high bias but cannot produce a maximum. Their net sign depends on the competition between the amplitude and strain terms. With $h > 0$, this picture places the frequency maximum within the plastic-flow window above threshold, consistent with the maxima at V ≈ 1.5–2 $V_{th}$ in Figure 3. The relative contributions of bulk and contact regions may explain differences in the high-bias phonon response between the two *o*-$TaS_3$ devices shown in Figures 3(b) and 3(d). In particular, the phonon frequency decreases below its initial value in one device, whereas it approximately returns to the zero-bias value in the other. These differences may reflect variations in the local strain distribution and the relative position of the Raman-probed region with respect to the electrical contacts. The proposed interpretation is also qualitatively consistent with the substantial elastic anomalies and enhanced internal friction reported in *o*-$TaS_3$ above the depinning threshold[35–38,53].

The absence of comparable Raman-frequency anomalies in $NbSe_3$ and $(TaSe_4)_2I$ suggests that the coupling between the measured optical phonons and the driven CDW state differs among these materials. Previous elastic studies show that $NbSe_3$ exhibits a substantially smaller depinning-induced elastic anomaly than *o*-$TaS_3$, with the reported modulus change differing by approximately two orders of magnitude[38]. This comparison suggests that the macroscopic lattice response to CDW depinning is considerably weaker in $NbSe_3$. However, because these elastic measurements probe low-frequency collective deformation rather than the microscopic restoring forces of a specific Raman-active optical phonon, their magnitudes cannot be directly compared with the Raman-frequency response. The weaker elastic anomaly is therefore used here as qualitative evidence of a less pronounced CDW–lattice mechanical response in $NbSe_3$, consistent with the absence of a resolvable Raman-frequency anomaly. In addition, $NbSe_3$ remains metallic below its CDW transitions[16,17,38], and the residual free carriers provide an additional screening channel that may reduce the sensitivity of lattice dynamics to CDW deformation. It suggests that any depinning-induced renormalization of optical phonon frequencies in $NbSe_3$ is likely to fall below the experimental resolution or to be masked by other small bias-dependent effects. The contrasting elastic responses of $NbSe_3$ and *o*-$TaS_3$ provide useful qualitative context for their different Raman behaviors. In $NbSe_3$, the persistence of normal carriers enables stronger electronic screening, while the reported depinning-induced elastic anomaly is comparatively small and occurs over a relatively narrow voltage range[38]. In contrast, *o*-$TaS_3$ is fully gapped in the CDW state and exhibits a substantially larger and broader elastic response, together with persistent internal friction above the depinning threshold[38,53]. These observations indicate that depinning couples differently to the collective lattice response in the two materials. Although they do not directly determine the behavior of individual Raman-active optical phonons, the stronger lattice response of *o*-$TaS_3$ is qualitatively consistent with the pronounced Raman-frequency anomaly observed experimentally. The elastic studies of $(TaSe_4)_2I$ revealed similar depinning-induced behavior observed in other quasi-1D CDW conductors, namely a softening of the elastic moduli accompanied by an increase in internal friction near $V_{\mathrm{th}}$ [54,55]. However, the magnitude of these anomalies is much smaller than in *o*-$TaS_3$ and is comparable to that reported for $NbSe_3$. This observation suggests a comparatively weaker collective mechanical response to depinning. The absence of a resolvable Raman-frequency anomaly in $(TaSe_4)_2I$ may therefore reflect weaker coupling of the measured phonons to the driven CDW state, screening effects, or simply a frequency renormalization below the experimental sensitivity.

The analysis of the intensity of phonon peaks in inelastic light scattering is always a complicated task[56–58]. In general, one needs to calculate a Raman tensor, which is challenging for CDW materials and would constitute a separate study. Experimentally, we observed a pronounced non-monotonic evolution of the absolute Raman intensity in $(TaSe_4)_2I$ and $NbSe_3$ nanowires (see Figures S9 (b-d) and S10 (b-d)). It was characterized by a reduction in intensity near the depinning threshold voltage $V_{\mathrm{th}}$, followed by a recovery at higher bias. A qualitatively similar variation is observed in the Si substrate signal, demonstrating that a substantial part of the absolute intensity modulation arises from bias-dependent optical properties of the CDW material on top of the Si substrate. Such a contribution may originate from changes in the complex dielectric response of the CDW nanowire, which can modify absorption, reflection, transmission, and the efficiency with which light reaches and returns from the underlying substrate. Importantly, however, normalization of the CDW Raman intensity to the simultaneously measured Si signal does not eliminate the depinning-associated anomaly. The ratios $I_{\mathrm{CDW}}/I_{\mathrm{Si}}$ retain pronounced bias dependence in both $(TaSe_4)_2I$ and $NbSe_3$, suggesting that a purely optical attenuation or collection effect is insufficient to explain the measured response. Instead, the comparison between the absolute and Si-normalized intensities suggests that the measured Raman response contains both a common optical contribution and an additional mode-dependent contribution that is not removed by normalization to the Si signal.

This behavior can be understood qualitatively by considering the factors that determine the measured Raman intensity. The number of Raman-scattered photons depends on both the intrinsic Raman scattering efficiency and the optical propagation through the material[58,59]. Simplistically, the bias-dependent Raman intensity can be expressed as $I_{Raman}(V) = F_{opt}(V)|\chi_R(V)|^2$, where $F_{opt}(V)$ represents the combined optical factors affecting the excitation and collection of Raman photons, including propagation, absorption, reflection, transmission, interference, and collection efficiency, while $\chi_R(V)$ represents the intrinsic Raman susceptibility, or Raman-tensor contribution, of the investigated phonon mode. The latter contains information about the phonon response, electron–phonon coupling, and the electronic state of the material. This representation illustrates two conceptually distinct channels through which an applied bias can modify the measured Raman intensity: a change in the optical coupling factor, $F_{opt}(V)$, and a change in the intrinsic Raman susceptibility, $\chi_R(V)$. The applied electrical bias can change $\chi_R(V)$ for CDW material but not for the Si substrate. However, $F_{opt}(V)$ can change for Raman scattering from Si substrate since the light has to pass through the CDW material on top of Si substrate twice. The pronounced bias dependence of the Si Raman signal provides experimental evidence that the optical factor is not constant during CDW depinning. The persistence of bias-dependent variations after normalization to the Si signal indicates that the intensity response cannot be described by a single common multiplicative optical factor. The residual variations likely arise from changes in the intrinsic Raman susceptibility of the CDW phonons, differences in the optical propagation and collection factors for the nanowire and substrate, or a combination of these contributions. Previous electro-optic and dielectric studies support our interpretation. It is known that CDW depinning can substantially modify the optical response of quasi-1D CDW conductors through changes in local CDW strain, polarization, and electronic screening[40,41,60]. Voltage-dependent infrared transmission and electro-reflectance measurements revealed bias-induced optical changes in sliding CDW systems, where the electro-reflectance response was interpreted as being proportional to the local CDW strain and polarization[40]. Infrared reflectance measurements on *o*-$TaS_3$ further demonstrated measurable optical changes associated with CDW depinning, while theoretical studies showed that free-carrier screening and disorder can strongly influence the dielectric response of collective CDW modes[41,60].

The non-monotonic character of the response is also notable. The strongest intensity changes occur near the depinning regime, where the CDW evolves from a predominantly pinned state toward collective sliding. This regime can involve spatially heterogeneous CDW deformation, phase-slip processes, and redistribution of electronic screening, all of which could influence both the optical coupling and the intrinsic Raman response. At higher bias, as sliding becomes more established, both the absolute and normalized intensities tend to recover, although the magnitude and detailed evolution are material-dependent. We therefore refrain from assigning the recovery to a single microscopic mechanism; instead, the results indicate that the depinning region produces the strongest perturbation to the combined electronic, lattice, and optical response. The differences between $NbSe_3$, $(TaSe_4)_2I$, and $o\text{-}TaS_3$ further emphasize this material dependence. In $NbSe_3$, residual normal carriers below the CDW transitions can provide substantial electronic screening, which may contribute to the strong bias dependence of both the optical response and Raman susceptibility. Elastic measurements additionally show that the internal friction in $NbSe_3$ exhibits a relatively narrow anomaly near depinning and decreases in the sliding state[38], consistent with a comparatively localized dynamical crossover. In contrast, $o\text{-}TaS_3$ exhibits a broad increase in internal friction extending well above the depinning threshold[37], and its Raman response is dominated by the pronounced frequency anomaly rather than a systematic intensity modulation. These differences suggest that the balance between lattice deformation, electronic screening, optical coupling, and mode-specific Raman susceptibility varies substantially among the three CDW materials examined here.

## IV. CONCLUSIONS

We investigated the bias-dependent Raman response of three quasi-1D CDW materials, $o\text{-}TaS_3$, $(TaSe_4)_2I$, and $NbSe_3$, across the transition from the pinned to the sliding CDW regime. Despite exhibiting qualitatively similar nonlinear electrical transport characteristics, the three materials demonstrate distinctly different Raman signatures of depinning. In $o\text{-}TaS_3$, the optical phonon mode near 290 $cm^{-1}$ exhibits pronounced hardening in the vicinity of the depinning threshold, followed by softening at higher bias. This non-monotonic response indicates that the electrically driven CDW state modifies the effective lattice restoring forces associated with this phonon. The observed behavior is qualitatively consistent with changes in the CDW configuration and its coupling to lattice vibrations, although the microscopic mechanism cannot be uniquely established from the present measurements. In contrast, $(TaSe_4)_2I$ and $NbSe_3$ exhibit no clearly resolved systematic phonon-frequency anomalies but show substantial bias-dependent Raman intensity modulation. The simultaneous variation of the Raman signals from the CDW nanowires and the underlying Si substrate indicates that changes in optical coupling contribute to the measured response. The persistence of mode-dependent variations after normalization to the Si signal suggests contributions that include changes in the intrinsic Raman susceptibility of the driven

CDW materials. The differences among the three systems are qualitatively consistent with their distinct electronic structures, screening properties, and previously reported elastic responses. Accurate knowledge of the electron-phonon condensate behavior at the depinning threshold is the key to understanding the energy-dissipation mechanisms in CDW sliding.

# V. METHODS

## Sample Preparation and Characterization

The individual CDW nanowires were placed on a $Si/SiO_2$ substrate by exfoliating high-quality crystals and contacted in a two-terminal configuration with electron-beam lithography and electron-beam metal deposition. Additional silver paste was added to the fabricated pads to create large-area electrical contacts, while patterned metal electrodes defined the voltage probes, enabling simultaneous electrical transport and Raman measurements under applied bias. The measurements for SEM imaging (JEOL JSM-6610) were performed at 30 keV with a working distance of 10 mm.

## Raman Spectroscopy Measurements

Raman spectroscopy measurements were performed in a backscattering geometry. A 488 nm excitation wavelength was used for *o*-$TaS_3$ and $NbSe_3$, while a 633 nm laser was employed for $(TaSe_4)_2I$. The excitation laser frequency was selected to provide the clearest scattering spectra. The laser power incident on the samples was maintained at approximately 250 µW during the bias-dependent Raman measurements. The nanowire samples were positioned such that their longitudinal axes were perpendicular to the polarization direction of the incident laser light. The focused laser spot typically had a diameter of approximately 0.5 µm - 1 µm, with a Gaussian spatial intensity distribution. When the laser is centered on the nanowire, a large portion of the incident light power passes through the nanowire.

To estimate laser-induced heating during Raman measurements, temperature-dependent Raman spectroscopy was performed on *o*-$TaS_3$ over the range of 90–150 K under zero applied electrical bias. The temperature dependence of the selected Raman phonon mode was used to determine its local temperature sensitivity. Additional laser-power-dependent Raman measurements were performed at a fixed stage temperature of 100 K (Figure S8). The laser-induced temperature rise was estimated by comparing the measured power-induced Raman frequency shift with the temperature-dependent phonon frequency calibration, $\Delta T = \frac{\Delta\omega_{Power}}{d\omega/dT}$.

## Electrical Measurements

Electrical measurements were carried out using a cold stage (Linkam HFS350EV-PB4), with the samples mounted on the heating element. Electrical contacts were made using manually positioned tungsten probes connected to the sample electrodes. A source-measure unit (Keithley 2400) was used to apply the DC bias.

## Acknowledgments

The work at UCLA was supported by the Vannevar Bush Faculty Fellowship (VBFF) to A.A.B. under the Office of Naval Research (ONR) contract N00014-21-1-2947 on One-Dimensional Quantum Materials. The work at UCR and the University of Georgia was supported, in part, *via* the subcontracts of the ONR project N00014-21-1-2947. The nanofabrication of the test structures was performed at the California NanoSystems Institute (CNSI).

## Author Contributions

A.A.B. proposed the idea of the study, supervised the project, and contributed to the data analysis. Z.E.N. conducted transport and Raman spectroscopy measurements of CDW devices under bias, led the data analysis, and wrote the first version of the manuscript. M.T. fabricated test structures, assisted with transport measurements, and contributed to data analysis. S.G. assisted with the device fabrication and contributed to data analysis. R.K.L. contributed to the theoretical interpretation of the results. N.S. prepared *o*-$TaS_3$ and $(TaSe_4)_2I$ crystals and performed microscopy and materials characterization. T.S. supervised material synthesis and characterization. All authors participated in the manuscript preparation.

## Competing Interests

The authors declare no competing interests.